\RequirePackage{fix-cm}

\documentclass[pdflatex,sn-mathphys-num]{sn-jnl}%

\usepackage{comment}
\usepackage{graphicx}%
\usepackage{multirow}%
\usepackage{amsmath,amssymb,amsfonts}%
\usepackage{amsthm}%
\usepackage{mathrsfs}%
\DeclareFontFamily{U}{rsfs}{\skewchar\font127}
\DeclareFontShape{U}{rsfs}{m}{n}{<-6> rsfs5 <6-8> rsfs7 <8-> rsfs10}{}
\usepackage[title]{appendix}%
\usepackage{xcolor}%
\usepackage{textcomp}%
\usepackage{manyfoot}%
\usepackage{booktabs}%
\usepackage{algorithm}%
\usepackage{algorithmicx}%
\usepackage{algpseudocode}%
\usepackage{listings}%
\usepackage{tabularx}%
\usepackage{array}%
\usepackage[acronym, nogroupskip, nopostdot, nonumberlist]{glossaries}%
\makenoidxglossaries
\newacronym{pet}{PET}{Positron Emission Tomography}
\newacronym{spect}{SPECT}{Single Photon Emission Computed Tomography}
\newacronym{mri}{MRI}{Magnetic Resonance Imaging}
\newacronym{ct}{CT}{Computed Tomography}
\newacronym{czt}{CZT}{Cadmium Zinc Telluride}
\newacronym{lso}{LSO}{Lutetium Oxyorthosilicate}
\newacronym{lyso}{LYSO}{Lutetium Yttrium Oxyorthosilicate}
\newacronym{sipm}{SiPM}{Silicon Photomultiplier}
\newacronym{doi}{DOI}{Depth of Interaction}
\newacronym{mipe}{MIPE}{Multiple Interaction Photon Event}
\newacronym{daq}{DAQ}{Data Acquisition}
\newacronym{asic}{ASIC}{Application-Specific Integrated Circuit}
\newacronym{sfp}{SFP}{Small Form-factor Pluggable}
\newacronym{fov}{FOV}{Field of View}
\newacronym{hv}{HV}{High Voltage}
\newacronym{adc}{ADC}{Analog-to-Digital Converter}
\newacronym{ac}{AC}{Anode--Cathode}
\newacronym{cts}{CTS}{Coarse Time Stamp}
\newacronym{tof}{TOF}{Time of Flight}
\newacronym{mlem}{MLEM}{Maximum-Likelihood Expectation Maximization}
\newacronym{pml}{PML}{Penalized Maximum Likelihood}
\newacronym{ssrb}{SSRB}{Single-Slice Rebinning}
\newacronym{rc}{RC}{Recovery Coefficient}
\newacronym{sor}{SOR}{Spill-Over Ratio}
\newacronym{fwhm}{FWHM}{Full Width at Half Maximum}
\newacronym{fwtm}{FWTM}{Full Width at Tenth Maximum}
\newacronym{roi}{ROI}{Region of Interest}
\newacronym{std}{SD}{Standard Deviation}
\newacronym{nema}{NEMA}{National Electrical Manufacturers Association}
\newacronym{pmma}{PMMA}{Polymethyl Methacrylate}
\newacronym{ucsc}{UCSC}{University of California, Santa Cruz}
\newacronym{cnr}{CNR}{Contrast-to-Noise Ratio}
\newacronym{pha}{PHA}{Pulse-Height Amplitude spectrum values}
\newacronym{tdc}{TDC}{Time-to-Digital Converter}
\newacronym{ctr}{CTR}{Coincidence Time Resolution}
\newacronym{fpga}{FPGA}{Field-Programmable Gate Array}
\newacronym{lor}{LOR}{Line-of-Response}

\newcommand{\EresMedFiveEleven}{6.6\%}
\newcommand{\CTRfwhm}{291~ns}
\newcommand{\CTRcal}{90~ns}
\theoremstyle{thmstyleone}%

\theoremstyle{thmstyletwo}%

\theoremstyle{thmstylethree}%

\begin{document}

\title[Article Title]{First imaging characterization of a 160-crystal dual-panel cross-strip CZT PET system}

\author*[1]{\fnm{Greyson} \sur{Shoop}}\email{grshoop@ucsc.edu}
\author[2]{\fnm{Gregory R.} \sur{Romanchek}}\email{romanch2@illinois.edu}
\author[1]{\fnm{Praveen G.} \sur{Bharathi}}\email{pgurunat@ucsc.edu}
\author[1]{\fnm{Max} \sur{Teicheira}}\email{mteichei@ucsc.edu}
\author[3]{\fnm{Ryan} \sur{Herbst}}\email{rherbst@slac.stanford.edu}
\author[1]{\fnm{Shiva} \sur{Abbaszadeh}}\email{sabbasza@ucsc.edu}

\affil*[1]{\orgdiv{Department of Electrical and Computer Engineering}, \orgname{Baskin College of Engineering, University of California Santa Cruz}, \orgaddress{\street{606 Engineering Loop}, \city{Santa Cruz}, \postcode{95064}, \state{CA}, \country{USA}}}

\affil[2]{\orgdiv{Department of Nuclear, Plasma, and Radiological Engineering}, \orgname{Grainger College of Engineering, University of Illinois Urbana-Champaign}, \orgaddress{\street{1308 W Green St}, \city{Urbana}, \postcode{61801}, \state{IL}, \country{USA}}}

\affil[3]{\orgname{SLAC National Accelerator Laboratory}, \city{Menlo Park}, \postcode{94025}, \state{CA}, \country{USA}}

\abstract{

\textbf{Background:} Cross-strip cadmium zinc telluride (CZT) detectors offer three-dimensional positioning and high energy resolution for positron emission tomography (PET). This study evaluates the performance of a scaled-up dual-panel PET scanner built from cross-strip CZT detectors. The system consists of two opposite panels, each holding eighty $40 \times 40 \times 5\ \text{mm}^3$ CZT crystals constructed from five columns of sixteen stacked crystals, providing a planar area of $20 \times 8\ \text{cm}^2$ CZT per panel and $40\ \text{mm}$ of CZT thickness along the incident photon direction. Energy and coincidence time resolution were measured on the assembled system, spatial resolution with a $^{22}$Na point source, and image-quality with an $^{18}$F-FDG-filled NEMA NU 4-2008 image-quality phantom. Phantom data were acquired at eight rotational orientations to mitigate limited-angle sampling artifacts and subsequently reconstructed using normalization-corrected maximum-likelihood expectation-maximization (MLEM) without attenuation or scatter correction.

\textbf{Results:} The system energy resolution over 4,682 functional calibrated anode channels was $6.9 \pm 1.8 \%$ FWHM (mean $\pm$ SD over anodes; median $6.6 \%$) at 511 keV and $5.5 \pm 1.4 \%$ FWHM (median $5.2 \%$) at 662 keV. The coincidence time resolution (CTR) was 291 ns FWHM without time calibration and 90 ns FWHM after a per-cathode channel time calibration applied to independent data. At the center of the field of view, the reconstructed spatial resolution was 1.44, 3.14 and 1.59 mm FWHM along the in-panel horizontal, orthogonal-panel, and vertical directions. In the image-quality phantom, hot rods of 2 mm diameter and larger were clearly resolved. Line-profile recovery coefficients ranged from 0.054 to 0.846 for rod diameters of 1–5 mm. Quantitative analysis at the 40$^{th}$ MLEM iteration yielded a uniform-region percentage standard deviation of 8.52\%, with spillover ratios of 12.79\% and 24.03\% in the water- and air-filled compartments, respectively. No scatter or attenuation correction was applied to the imaging data.

\textbf{Conclusions:} These preliminary findings demonstrate the feasibility of high-resolution PET imaging using a scaled-up dual-panel cross-strip CZT detector architecture. The results establish an experimental imaging baseline for further optimization of detector calibration, coincidence sensitivity, angular sampling and image reconstruction, supporting continued development toward high-resolution, organ-dedicated PET applications.
}

\keywords{Positron emission tomography, Organ-dedicated PET, Dual-panel PET, Cadmium zinc telluride, Cross-strip detector, Depth-of-interaction, Limited-angle tomography, MLEM reconstruction, NEMA NU 4 phantom}

\maketitle

\section{Background}\label{sec:background}

\Gls{pet} is a widely established molecular imaging modality that provides quantitative measurements of radiotracer distribution in oncology \cite{rohren2004clinical,gallamini2014positron, coleman1998clinical}, cardiology \cite{takalkar2005pet}, and neurology \cite{brooks1991pet,barrington2000clinical, tai2004applications}. Modern clinical \gls{pet} systems rely on \gls{tof} scintillation detectors, typically based on \gls{lso} or \gls{lyso} crystals, to achieve high sensitivity \cite{krishnamoorthy2018performance,surti2016advances}, excellent timing resolution ($\sim$200–400 ps) \cite{moses1999prospects, rausch2019performance, zhang2018performance, hsu2017studies}, and whole-body coverage \cite{brambillaPerformanceCharacteristicsObtained2005}.

However, scintillator-based \gls{pet} detectors remain constrained by several intrinsic limitations. Conventional detector modules, commonly coupled to \glspl{sipm}, typically achieve energy resolutions of approximately 9–12\% at 511 keV \cite{reddin2018performance, zhang2018performance}, limiting effective rejection of scattered events \cite{conti2009state}.

In addition, further reduction of crystal pixel size is challenging due to increased optical light sharing, fabrication complexity, and loss of sensitivity \cite{levin2002highres, lewellen2010challenge, gonzalez2022advances}. \Gls{doi} encoding also remains limited in many \gls{pet} systems, as accurate \gls{doi} estimation often requires more sophisticated detector architectures such as dual-ended readout \cite{shao2008novel}, phoswich detectors \cite{seidel1999depth}, or monolithic crystal designs \cite{li2008high}. Parallax errors arise from unknown \gls{doi} within thick crystals, while \glspl{mipe} and finite crystal segmentation also contribute to degradation of the spatial resolution \cite{chinUltraHighSpatialResolution2025}.

Semiconductor detectors based on \gls{czt} have emerged as a promising solution to several of these limitations. Unlike scintillator-based modules, \gls{czt} directly converts incoming gamma photons to charge carriers at room temperature, thereby eliminating the intermediate scintillation step \cite{knoll2010radiation}. The direct-conversion mechanism yields excellent energy resolution \cite{zheng2014performance}. Furthermore, \gls{czt} detectors can be fabricated with fine pixel pitches, down to the sub-millimeter range, providing intrinsic spatial resolution far beyond that of conventional scintillator arrays \cite{yin20123}.

Although \gls{czt} has been primarily adopted in advanced \gls{spect} and gamma-camera systems, where its excellent energy resolution supports multi-isotope imaging \cite{matsunari2024czt,benhaim2010dual} and improved scatter rejection, many of these advantages also translate to \gls{pet} applications with limited fields of view.

In applications where spatial resolution is prioritized, particularly under relatively low count-rate conditions where the comparatively limited timing resolution of \gls{czt} is not the dominant constraint, the excellent three-dimensional positioning capability, low electronic noise, and ability of \gls{czt} detectors to recover \glspl{mipe} make them a compelling alternative to conventional scintillator-based detectors.

Over the last two decades, CZT-based PET has been explored mainly in small-animal, organ-dedicated, and insert/zoom-in imaging geometries, where the benefits of direct conversion, fine intrinsic positioning, and high energy resolution can be exploited despite comparatively modest timing performance. Early proof-of-concept work by Zhang et al. \cite{zhang2005feasibility} demonstrated coincidence imaging with two 3D position-sensitive CdZnTe detectors, establishing the feasibility of direct-conversion semiconductor PET detector modules. Vaska et al. \cite{vaska2007prototype,vaska2009ultra} subsequently reported a compact full-ring CZT pixel-detector scanner for mouse-brain imaging, motivated by sub-millimeter spatial-resolution requirements in neurobiological mouse models. Myronakis and Darambara used Monte Carlo modeling to quantify the dependence of energy resolution and detection efficiency on charge-transport effects in pixelated \gls{czt} \cite{myronakis2011monte}. The Stanford/MIIL system developed by Levin et al. \cite{gu2011study,abbaszadeh2016characterization,abbaszadeh2017new} advanced a cross-strip, edge-on CZT architecture using monolithic $40 \times 40 \times 5~\mathrm{mm}^3$ crystals with 3D interaction positioning, high packing fraction, and RENA-3 ASIC readout. Other groups pursued pixelated CZT as a high-resolution virtual-pinhole or insert detector coupled to conventional LSO/LYSO PET detectors, demonstrating reconstructed resolutions near the sub-millimeter regime \cite{yin2014evaluation}. KAERI reported a two-detector CZT PET proof-of-concept using Redlen pixelated detectors and custom DAQ electronics \cite{jo2016preliminary}, while Illinois/H3D evaluated large-volume 3D CZT detector panels for Compton-enhanced PET, highlighting the potential of CZT to combine PET coincidence detection with Compton-kinematic event recovery \cite{jin2022experimental}. Collectively, these studies show that CZT offers exceptional energy resolution and intrinsic 3D positioning for high-resolution PET, but also identify persistent challenges in coincidence timing, channel count, electronics scalability, event-throughput capability, and large-area system integration (Table~\ref{CZT_literature}).

The present system builds on the cross-strip, 3D-position-sensitive \gls{czt} detector developed at Stanford by Levin's group, based on monolithic $40 \times 40 \times 5\ \text{mm}^3$ crystals with 1~mm anode pitch interspersed with charge-steering electrodes \cite{gu2011study}. Single-detector characterization at 511 keV established a best-depth-bin energy resolution of 3.06\,$\pm$\,0.39\% full width at half maximum (FWHM) and a coincidence point spread function (PSF) of 0.78\,$\pm$\,0.10~mm; a \gls{doi} resolution of 0.44\,$\pm$\,0.07~mm, derived from the cathode-to-anode signal ratio, was measured with a collimated $^{137}$Cs beam (662~keV) \cite{gu2011study}. A subsequent 12-crystal, 468-channel two-panel sub-system integrating the RENA-3 \gls{asic} readout chain was characterized at 7.35\,$\pm$\,1.75\% FWHM mean anode energy resolution at 511 keV after depth correction, with a 37~ns FWHM coincidence time resolution \cite{abbaszadeh2016characterization}; after optimization of the steering-electrode bias, the energy resolution over the 468 anodes was 7.43\,$\pm$\,1.02\% FWHM \cite{abbaszadeh2017new}. A Compton-kinematics framework for resolving intra-crystal and inter-crystal \glspl{mipe} was developed in this geometry; simulation studies demonstrated that lowering the per-interaction trigger threshold to approximately 10~keV could recover an order of magnitude in coincidence sensitivity by retaining correctly positioned scatter sequences \cite{abbaszadeh2018positioning}.

At UCSC, the detector concept was re-targeted toward an add-on \gls{pet} geometry for head-and-neck cancer imaging. A simulation-based design study compared two-panel, lengthened two-panel, four-panel, and full-ring geometries, identifying the two-panel configuration as the preferred trade-off between contrast recovery and patient access \cite{li2020design}. \Gls{asic} throughput analysis selected a half--half RENA-3 channel-partitioning scheme over the alternating mapping used in earlier prototypes, improving the per-channel readout rate by 2.82\% \cite{li2019influence}. The readout was redesigned around a modular \gls{daq} chain based on PicoZed Zynq system-on-modules and 30:1 fan-in boards, with high-voltage biasing fanned out directly to the intermediate boards; full-chain electronic noise was characterized at 4.33\,$\pm$\,0.30\% FWHM at 511-keV-equivalent charge injection, lowering the per-interaction trigger threshold from approximately 100~keV to 10--50~keV \cite{wang2021development}. A bonding process based on gold-stud bumps and polymer epoxy on a low-permittivity polyimide substrate was developed to integrate cross-strip \gls{czt} crystals with the modular electronics at panel scale; characterization of 110 individual bonded modules and a single-panel housing populated with 80 crystals yielded mean energy resolutions of 4.40\,$\pm$\,0.53\% FWHM at 662~keV and 5.85\,$\pm$\,0.73\% FWHM at 511~keV without depth correction \cite{enlow2023impact}.

The present work reports the first bilateral assembly and preliminary imaging characterization of the cross-strip \gls{czt} detector platform described above. The current build comprises two opposing panels, each populated with 80 cross-strip \gls{czt} crystals ($40 \times 40 \times 5$~mm$^3$) stacked edge-on as 40 dual-crystal modules in an anode--cathode--cathode--anode (ACCA) configuration, providing an active panel area of $20 \times 8\ \text{cm}^2$ and 4~cm of \gls{czt} along the photon-traversal direction. The two panels are read out by the modular \gls{daq} chain detailed in Section~\ref{sec:methods}. This study does not claim \gls{nema} NU 4-2008 conformance; the standard's image-quality phantom is adopted as a common reference geometry to permit qualitative comparison with \gls{nema}-evaluated systems in the literature and with future iterations of the present system. We report system-wide energy resolution and coincidence time resolution measured on the assembled detector, three-axis spatial resolution and the associated anisotropy ratio derived from a $^{22}$Na point-source sweep, and image-quality metrics---recovery coefficients, spillover ratios, uniformity, and contrast-to-noise ratio---computed from an eight-orientation acquisition of the \gls{nema} NU 4-2008 image-quality phantom. These measurements establish a preliminary imaging baseline for the two-panel configuration and inform subsequent preclinical imaging studies and the progressive scale-up of the system toward large panel coverage.

\begin{table}[htbp]
\caption{CZT-based PET systems with measured coincidence data published in peer-reviewed journals, compared with this work.}\label{CZT_literature}
\centering
\setlength{\tabcolsep}{4pt}
\renewcommand{\arraystretch}{1.15}
\newcolumntype{Y}{>{\footnotesize\raggedright\arraybackslash\hspace{0pt}}X}
\begin{tabularx}{\linewidth}{>{\footnotesize\raggedright\arraybackslash}p{0.17\linewidth}YYYY}
\toprule
 & Stanford (Levin) \cite{gu2011study,abbaszadeh2017new,abbaszadeh2018positioning}
 & KAERI (Ha) \cite{jo2016preliminary}
 & Illinois / H3D (Meng, He) \cite{jin2022experimental}
 & UCSC (Abbaszadeh), \textbf{this work} \cite{wang2021development,enlow2023impact} \\
\midrule
Application
 & Small animal
 & Proof of concept
 & Small animal; Compton-enhanced PET
 & Organ-dedicated (head and neck) \\
Geometry
 & 4-panel box (2 opposing panels built)
 & Two opposing detectors
 & 4 panels, $2\times2$ crystals each
 & Dual-panel, $5\times16$ crystals per panel \\
FOV
 & $8\times8\times8$~cm$^3$
 & n/r
 & $\sim$8~cm between opposite panels
 & $20\times8$~cm$^2$ per panel, 4~cm deep \\
CZT crystals
 & 12 (192 in full design)
 & 2
 & 16
 & 160 (80 per panel) \\
Crystal dimensions
 & $40\times40\times5$~mm$^3$, cross-strip\textsuperscript{a}
 & $19.4\times19.4\times6$~mm$^3$, $8\times8$ pixels, 2.2~mm pitch
 & $22\times22\times10$~mm$^3$, $11\times11$ pixels, 1.9~mm pitch
 & $40\times40\times5$~mm$^3$, cross-strip\textsuperscript{a} \\
Electronics
 & RENA-3 ASIC; 468 anode, 48 cathode channels
 & Discrete shapers, 65~MS/s 12-bit ADCs, FPGA
 & H3D 3-D readout; anode-triggered timing
 & RENA boards to PicoZed FPGA; 1,280 cathode channels \\
Energy resolution (FWHM, 511~keV)
 & $7.43\pm1.02$\%\textsuperscript{b}
 & 3.75\%
 & $\sim$1.1\%\textsuperscript{d}
 & $6.9\pm1.8$\% \\
Coincidence time resolution
 & 37~ns\textsuperscript{c}
 & n/r
 & $\sim$100~ns\textsuperscript{e}
 & 90~ns\textsuperscript{f} \\
\bottomrule
\end{tabularx}

\vspace{3pt}
\begin{minipage}{\linewidth}\scriptsize\raggedright
n/r: not reported.
\textsuperscript{a}Edge-on, 1~mm anode pitch and 5~mm cathode pitch.
\textsuperscript{b}Mean over 468 anodes; single-anode best case $3.06\pm0.39$\% \cite{gu2011study}.
\textsuperscript{c}After per-cathode time calibration.
\textsuperscript{d}5.4~keV, single-site interactions.
\textsuperscript{e}No depth-dependent timing correction applied.
\textsuperscript{f}After per-cathode time calibration.
\end{minipage}
\end{table}
\section{Methods}\label{sec:methods}

\subsection{System Specification}\label{sec:sys_spec}

\begin{figure}[htbp]
\centering
\includegraphics[width=0.9\textwidth]{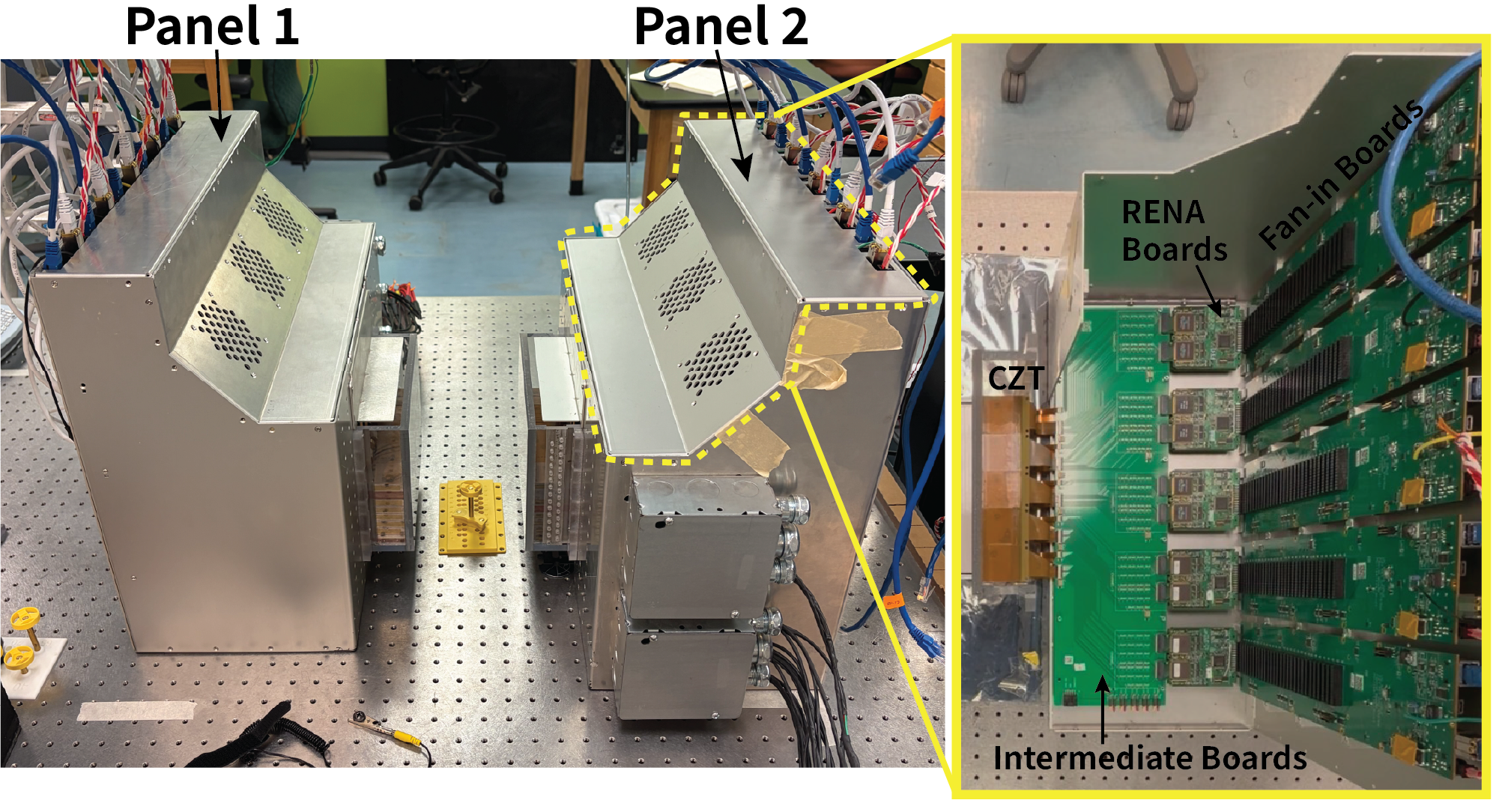}
\caption{The \gls{ucsc} dual-panel \gls{pet} system. Each panel holds 80 edge-on $40 \times 40 \times 5$~mm$^3$ \gls{czt} crystals in its enclosure along with its data acquisition electronics. Inset: inside one panel, the \gls{czt} stack with its flexible circuits, intermediate board connecting a row of five crystals to five RENA boards, and the fan-in boards. Each column can hold up to 30 rows of \gls{czt} crystals.}\label{two-panel-system}
\end{figure}

The \gls{ucsc} dual-panel \gls{czt} \gls{pet} system (Figure~\ref{two-panel-system}) comprises two opposing planar panels of edge-on cross-strip \gls{czt} crystals. Each CZT crystal measures $40 \times 40 \times 5$~mm$^3$ and faces the \gls{fov} with its $40 \times 5$~mm$^2$ edge, providing 40~mm of \gls{czt} for a photon at normal incidence. Each panel holds 80 crystals in five columns of 16. The columns are placed side by side along the horizontal direction ($x$), and the crystals of a column are stacked along their 5~mm thickness in the vertical direction ($z$). Two stacked crystals form a module in an anode--cathode--cathode--anode (ACCA) configuration \cite{abbaszadeh2016characterization, enlow2023impact}. The panel housing and electronics accommodate up to 30 crystals per column, of which 16 are currently populated, allowing the addition of more detectors with a modular design that requires additional \gls{czt}, intermediate boards, and RENA boards.

Each crystal carries 39 anode strips (1~mm pitch) and 8 orthogonal cathode strips (5~mm pitch), with a biased steering electrode between the anodes that is not read out \cite{gu2011study, enlow2023impact}. The anodes give the energy and the $x$ coordinate, and the cathodes give the coordinate along the photon direction ($y$) and the coincidence timing. The cathodes were biased at $-600$~V and the steering electrode at $-80$~V \cite{enlow2023impact}.

Each crystal is read out by its own RENA board, which carries two 36-channel RENA-3 \glspl{asic} (NOVA R\&D, Riverside, CA, USA) with a 1.1~\textmu s slow-shaper peaking time, one 12-bit \gls{adc} per \gls{asic}, and a \gls{fpga} that time-stamps and transmits each read-out. The 16 RENA boards of a column connect to one fan-in board with a Zynq system-on-module, forming a node (five per panel). Each node sends its data over 1~Gb/s Ethernet to the \gls{daq} computer, which records the hits in list mode. Coincidences are formed offline through a pipeline that pairs channel triggers into anode--cathode singles events and then into coincidences, each with the end-point coordinates of its \gls{lor} (Section~\ref{sec:daq_pipeline}). A 50~MHz clock and a common counter reset from a master node reach all boards, which time-stamp their read-outs with a 42-bit \gls{cts} counter (20~ns per cycle).

\subsection{Data Acquisition and Processing Pipeline}\label{sec:daq_pipeline}

All acquisitions were taken in the \gls{daq}'s normal mode, in which a RENA board is read out only when the trigger includes at least one anode and one cathode of its crystal. Each read-out of an \gls{asic} carries its \gls{cts} and, for each triggered channel, the 12-bit pulse height and the U and V samples of the fine-time circuit (Section~\ref{sec:timing}). Offline, the hit stream is turned into a list of coincidences in five steps.

\begin{enumerate}
    \item \textbf{Energy calibration.} The pulse-height \gls{adc} values recorded by each channel are converted to energy in keV with per-channel linear calibration coefficients (gain and offset) determined by a two-point photopeak calibration from independent $^{68}$Ge and $^{137}$Cs point source acquisitions. Anode channels with missing coefficients are removed from the dataset.
    \item \textbf{Energy windowing.} Events are retained if the anode's calibrated energy lies within 470--570~keV. Applying this energy filter to anode events prior to pairing selects interactions that deposit photopeak energy on a single anode strip.
    \item \textbf{Anode--cathode pairing.} Within each crystal, the energy-filtered events are first sorted by \gls{cts}. Each anode event is paired with the first unpaired cathode whose \gls{cts} difference is within the anode--cathode (\acrshort{ac})\glsunset{ac} pairing window of $\pm25$~\gls{cts} ($\pm500$~ns).
    \item \textbf{Coincidence sorting.} Anode--cathode pairs are assigned to panel 1 or panel 2 and sorted by the \gls{cts} of their cathode, the timing electrode. For each panel-1 pair, the first pair in panel 2 whose cathode \gls{cts} lies within the coincidence window ($\pm W$) of the panel-1 pair's cathode \gls{cts} is then taken with the panel-1 pair as a prompt coincidence.
    \item \textbf{Three-dimensional positioning.} Each end point of a coincidence is assigned a fixed position from a channel-to-coordinate look-up table. The in-panel horizontal axis $x$ is the center of the triggered anode strip (1~mm pitch), the axis normal to the panels $y$ is the center of the triggered cathode strip (5~mm pitch), and the in-panel vertical axis $z$ is the interaction depth between the anode and cathode strip. The depth between the electrode planes is estimated from the cathode-to-anode signal ratio (C/A), which encodes the interaction depth to sub-millimeter precision in this electrode geometry \cite{gu2011study, abbaszadeh2016characterization}.
\end{enumerate}

Specifications and as-built performance of the current system are summarized in Table~\ref{tab:system-spec}.

\subsection{Performance Characterization}\label{sec:detector_char}

Image quality depends on the energy resolution, the \gls{ctr}, and the three-dimensional positioning of interactions. This section describes how the system-wide energy and timing performance were measured, and how the \gls{doi} response of a single crystal was characterized.

\begin{table}[htbp]
\caption{\gls{ucsc} dual-panel \gls{pet} scanner: specifications and measured performance of the current build.}\label{tab:system-spec}
\centering
\small
\begin{tabularx}{\textwidth}{@{}l>{\raggedright\arraybackslash}p{0.33\textwidth}>{\raggedright\arraybackslash}X@{}}
\toprule
Detector    & Crystal material                & CdZnTe (CZT) \\
            & Crystal dimensions              & $40 \times 40 \times 5$~mm$^3$ (40~mm along the panel normal) \\
            & Anode strips                    & 39 per crystal; 100~\textmu m width; 1~mm pitch \\
            & Cathode strips                  & 8 per crystal; 4.9~mm width; 5~mm pitch \\
            & Steering electrode              & 38 strips (400~\textmu m) between the anodes, one biased grid; not read out \\
            & Readout channels                & 47 per crystal (39 anodes, 8 cathodes) \\
            & Module configuration            & Dual-crystal ACCA stack ($40 \times 40 \times 10$~mm$^3$) \\
\midrule
System      & Number of panels                & 2 \\
            & Crystals per panel              & 80 \\
            & Total crystals / channels       & 160 / 7,520 \\
            & Panel face                      & $20 \times 8$~cm$^2$ \\
            & CZT depth along the panel normal & 40~mm \\
            & Panel separation (face to face) & 204~mm \\
            & Cathode / steering              & $-600$~V / $-80$~V \\
            & Front-end \acrshort{asic}       & 2 $\times$ RENA-3 (NOVA R\&D) per crystal \\
            & Time stamp                      & 42-bit \acrshort{cts} at 50~MHz (20~ns) and U/V fine time (490~kHz) \\
\midrule
Performance & Energy resolution at 511~keV    & $6.9 \pm 1.8$\% FWHM (mean $\pm$ \acrshort{std} over 4,682 anode channels; median \EresMedFiveEleven) \\
            & Coincidence time resolution     & \CTRfwhm{} FWHM without time calibration; \CTRcal{} FWHM after per-cathode time calibration (cathode--cathode, $^{22}$Na) \\
\bottomrule
\end{tabularx}
\end{table}

\subsubsection{Energy Performance}\label{sec:energy-methods}

Due to variations in channel gain and baseline voltage, the \gls{pha} of every channel (the \gls{adc} value sampled from the peak-detected slow-shaper output) is converted to energy in keV with a per-channel linear calibration. Independent acquisitions of two mono-energetic gamma sources, $^{68}$Ge (511~keV) and $^{137}$Cs (662~keV), are used to provide known photopeak energy values for the calibration. The calibration software built in Python takes the anode hits for each anode channel and histograms the \gls{adc} values for automated photopeak fitting. The photopeak spectrum is fitted by least squares with each bin weighted by the inverse of its counts, and with a low-energy tailed Gaussian photopeak model on an exponential background based on the Hypermet short-tail form \cite{phillips1976automatic}, which describes the incomplete charge collection of a semiconductor detector,
\begin{equation}\label{eq:anode-fit}
    y(x) = A\left\{ \exp\!\left[-\frac{(x-\mu)^2}{2\sigma^2}\right] + R\, e^{(x-\mu)/\beta}\, \operatorname{erfc}\!\left[\frac{x-\mu}{\sqrt{2}\,\sigma} + \frac{\sigma}{\sqrt{2}\,\beta}\right] \right\} + B\, e^{-k x},
\end{equation}
where $y(x)$ is the expected number of counts in the bin centered at \gls{pha} $x$, $A$, $\mu$ and $\sigma$ the amplitude, centroid and standard deviation of the Gaussian core, $R$ and $\beta$ the relative amplitude and length of the tail, and $B$ and $k$ the amplitude and decay constant of the background.

The two centroids define the calibration line $E = m\,x + b$. The energy resolution of a channel, $R_E = \mathrm{FWHM}\,\times m / E_\gamma \times 100\%$, is the \gls{fwhm} of its fitted photopeak shape (core and tail), converted to keV with the channel gain, as a percentage of the line energy $E_\gamma$. We report the distribution of $R_E$ over the calibrated anode channels and the \acrshort{fwhm} of their summed spectrum in keV. Anode depth correction was not applied since with 100~\textmu m anode strips on a 1~mm pitch, the anode signal is nearly independent of the interaction position between the electrode planes (small-pixel effect \cite{gu2011study, barrett1995charge, gu2014study}).

\subsubsection{Depth of Interaction Performance}\label{sec:doi}

\begin{figure}[htbp]
    \centering
    \includegraphics[width=0.9\linewidth]{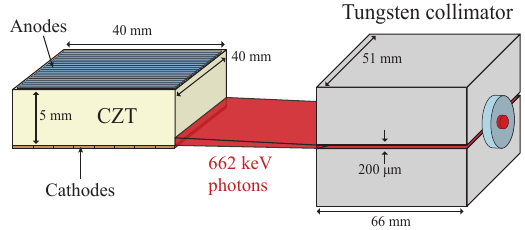}
    \caption{Set-up for the interaction-depth calibration. A $^{137}$Cs source behind a tungsten slit collimator (200~\textmu m aperture) produces a 662~keV fan beam parallel to the anode and cathode planes, incident on the $40 \times 5$~mm$^2$ edge face of a $40 \times 40 \times 5$~mm$^3$ cross-strip \acrshort{czt} crystal. The beam is stepped across the 5~mm anode--cathode thickness in 0.5~mm steps.}
    \label{fig:doi-fig}
\end{figure}

The position $z$ across the 5~mm crystal thickness is estimated from the ratio of the calibrated cathode and anode energies $r = E_\mathrm{C}/E_\mathrm{A}$ (C/A) \cite{gu2011study, abbaszadeh2016characterization}. Therefore, we calibrated $r$ against the position of interaction $z$ measured from the cathode plane. This was done with a tungsten slit-beam collimator scan on a single crystal where the fan beam is parallel to the electrode planes and incident on the $40 \times 5$~mm$^2$ crystal face along the anode strip (Fig.~\ref{fig:doi-fig}). The collimator was stepped across the crystal's thickness in 0.5~mm steps through ten positions across $z = 0$--$4.5$~mm, acquiring data for 15~min at each step.

At each position, anode hits with energy falling within 8\% of 662~keV were paired with cathodes (anode--cathode pairing) within a $\pm 1$~\textmu s ($\pm 50$~\gls{cts}) window. Data from events paired with the cathode nearest to the crystal face were kept for analysis. The inverse map of C/A to position was obtained by a linear least-squares fit
\begin{equation}\label{eqn:doi-map}
    z(r) = z_0 - a\,r ,
\end{equation}
The map is valid within the measured range of $\bar r$. The resolution in $z$ at each position was estimated as $\mathrm{FWHM}_z = 2.355\,\sigma_r\,\lvert \mathrm{d}z/\mathrm{d}r \rvert$, where $\lvert \mathrm{d}z/\mathrm{d}r \rvert = a$, the slope of the map (the change in depth per unit of C/A), converts the spread of C/A at a fixed beam position into a spread in depth.

\subsubsection{Timing Performance}\label{sec:timing}

Every RENA board counts the system-wide 50~MHz clock in a free-running counter we call the \gls{cts} (20~ns per cycle) which is latched when the RENA \gls{asic} first triggers. Time differences finer than one clock period are measured with an analog quadrature \gls{tdc}, the UV timestamp. A 490~kHz reference sine wave, distributed to all boards, drives a quadrature (RC--CR) network on each board, and a triggered channel samples the two outputs of the network, U and V \cite{gu2011study, abbaszadeh2016characterization}. After a per-channel correction that maps the sampled (U, V) ellipse onto a centered circle, the polar angle of the corrected sample $\tilde z = \tilde U + j\tilde V$ is the phase of the reference at the trigger, and the time difference of two events 1 and 2 is
\begin{equation}\label{eqn:dt-calculation}
    \Delta T = t_2 - t_1 = \frac{\psi}{2\pi f}, \qquad \psi = \arg\!\left(\tilde z_1\,\tilde z_2^{*}\right) \in (-\pi, \pi],
\end{equation}
unambiguous within half a reference period, $|\Delta T| < 1/(2f) \approx 1020$~ns. We define $\Delta T$ as the time of the panel-2 event minus that of the panel-1 event.

Coincidences are timed with the cathodes. A cathode strip (4.9~mm wide) is about as wide as the crystal is thick, so charge is induced on it from the moment of interaction, whereas a 100~\textmu m anode strip sees induced charge only once electrons drift near the electrode \cite{gu2011study, abbaszadeh2016characterization}.

The raw \gls{ctr} was measured with the $^{22}$Na point source (Section~\ref{sec:acquisition_protocols}), with wider windows than the imaging data so that the random background could be fitted (anode--cathode window 25 \gls{cts}, anode energy 470--552~keV, coincidence window $\pm 50$ \gls{cts}) and without per-channel offset correction. The cathode--cathode $\Delta T$ distribution was fitted with a Gaussian plus a constant for random and mispaired coincidences. The \gls{ctr} is the \acrshort{fwhm} of the Gaussian.

To estimate the \gls{ctr} achievable once channel delays and depth-dependent walk are corrected, a per-cathode linear time calibration (a constant delay plus terms in C/A and in the anode-to-cathode trigger-time difference, both of which track the interaction depth) was fitted to $2.66 \times 10^{6}$ cathode--cathode coincidences from the normalization studies. Following the list-mode calibration of \cite{reynolds2011convex}, each cathode has a constant delay plus walk terms where the coefficients minimize the sum of absolute residuals (L1 norm) \cite{freese2017robust}.

\subsubsection{Randoms and Frame Loss}\label{sec:sensitivity}

All fan-in boards share a single list-mode writer, which for these acquisitions wrote to an external USB hard disk and sustained at most $\approx 3$--$4.5 \times 10^{4}$ data frames per second. Frames arriving while a node's buffer was full were discarded. The data rate depends on the singles rate rather than on the coincidence rate alone; for $^{22}$Na, the 1,275 keV gamma ray emitted with each decay also triggers the detectors and adds to the data rate. Each node counts the frames it discards ($N_{\text{drop}}$), and the writer counts the frames it writes ($N_{\text{written}}$). We report this loss as the frame-loss fraction $f_{\text{loss}} = N_{\text{drop}} / (N_{\text{written}} + N_{\text{drop}})$ of each acquisition. Whole frames are lost after the detectors, so the recorded events are not altered, but fewer coincidences are recorded, and the loss differs between nodes and with count rate.

The randoms in the image coincidence window ($\pm 10$ \gls{cts}) were estimated from the flat floor at cathode \gls{cts} differences of 30--50 in the same acquisitions sorted with a $\pm 50$ \gls{cts} window. The randoms fraction in $\pm 10$ \gls{cts} was then applied to the image data. Trues are the prompts minus randoms.

\subsection{Imaging Experiments}\label{sec:imaging_experiments}

This study reports a preliminary imaging characterization of the scaled-up system configuration. The acquisitions and analyses below do not claim \gls{nema} NU 4-2008 conformance; the standard's image-quality phantom is adopted here as a common reference geometry to permit qualitative comparison with \gls{nema}-evaluated systems in the literature and with future iterations of the present system. Departures from the standard's reconstruction prescription (notably the use of \gls{mlem} in place of filtered back-projection, and the use of an eight-position phantom rotation to mitigate limited-angle artifacts) are detailed in Section~\ref{sec:reconstruction}.

\subsubsection{Phantoms}\label{sec:phantoms}

The normalization phantom is a fillable planar source (Fig.~\ref{fig:norm-phantom}b). A \gls{pmma} casing of $231 \times 110 \times 9$~mm$^3$ with a handle encloses a rectangular active volume of $200 \times 80$~mm$^2$ and approximately 3~mm thickness, which matches the $20 \times 8$~cm$^2$ \gls{czt} area of each panel. The active volume is filled through two ports on one short side of the casing, each closed with a screw plug.

A $^{22}$Na point source (Eckert \& Ziegler Isotope Products) with a diameter of 250~$\mu$m and an activity of 5.6~MBq, enclosed in a $1~\text{cm}^3$ acrylic cube, was used for spatial-resolution characterization (Fig.~\ref{fig:setup}a).

The \gls{nema} NU 4-2008 image-quality phantom is a 50-mm-long, 30-mm-diameter cylinder made of \gls{pmma}. The first 20~mm of the phantom is solid \gls{pmma} containing five fillable rods of diameters 1, 2, 3, 4, and 5~mm. The remaining 30~mm of the phantom is a larger fillable chamber that houses two hollow cylinders, each 14~mm long with an 8~mm inner diameter; one is filled with air and the other with nonradioactive water. The chamber also provides a central uniform region used for noise and reference-mean quantification. A schematic representation of the \gls{nema} NU 4-2008 image-quality phantom and its main compartments is shown in Fig.~\ref{fig:setup}b,c.
\subsubsection{Acquisition Protocols}\label{sec:acquisition_protocols}

All imaging acquisitions (Normalization, Point-source, and Image-quality phantom) were processed with a coincidence window of $\pm W=10$~\gls{cts} ($\pm 200$~ns) meant to retain $\approx1.6\sigma$ of the raw coincidence time spectrum with \gls{fwhm}$=291$~ns (Section \ref{sec:results-ctr}).

\paragraph{Calibration acquisitions.}
Energy calibration data (Section~\ref{sec:energy-methods}) were acquired with a $^{68}$Ge point source (Eckert \& Ziegler; 1.37~MBq) for 25~min, followed by a $^{137}$Cs point source (Eckert \& Ziegler; 1.62~MBq) for 32~min where both sources were placed in the center of the \gls{fov}.

\paragraph{Coincidence-timing acquisition.}
The \gls{ctr} (Section~\ref{sec:timing}) was measured with the $^{22}$Na source at the first position of a horizontal sweep.

\begin{figure}[htbp]
\centering
\includegraphics[width=1.0\textwidth]{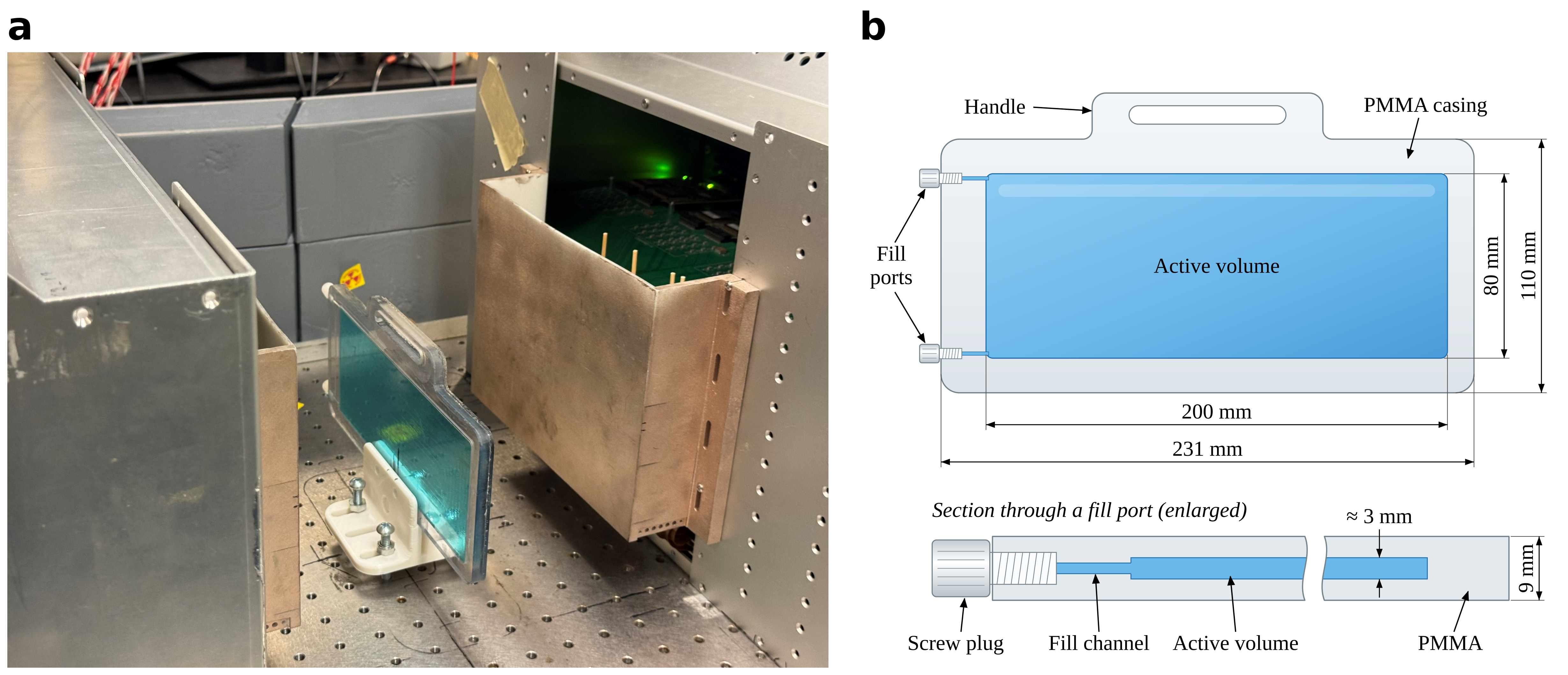}
\caption{The planar normalization phantom. (a) The phantom on its holder between the two panels. (b) Schematic of the phantom: front view of the \acrshort{pmma} casing, the $200 \times 80$~mm$^2$ active volume, and the two fill ports (top), and an enlarged section through a fill port showing the screw plug, the fill channel, and the approximately 3~mm thick active volume inside the 9~mm thick casing (bottom).}
\label{fig:norm-phantom}
\end{figure}

\paragraph{Normalization scan.}
A separate normalization scan was acquired using the planar normalization phantom positioned at the midplane of the \gls{fov}, between and parallel to the two panels (Fig.~\ref{fig:norm-phantom}a). The phantom was filled with 2~mL of $^{18}$F-FDG solution diluted and mixed with 46~mL of distilled water, for a total fill volume of 48~mL. The acquisition was conducted in multiple sessions to prevent overheating of the \gls{czt} detector system while maintaining stable operating conditions throughout the study. This approach ensured adequate count statistics across the sampled lines of response to support correction of detector efficiency variations and geometric non-uniformities across the dual-panel system.

\begin{figure}[htbp]
\centering
\includegraphics[width=1.0\textwidth]{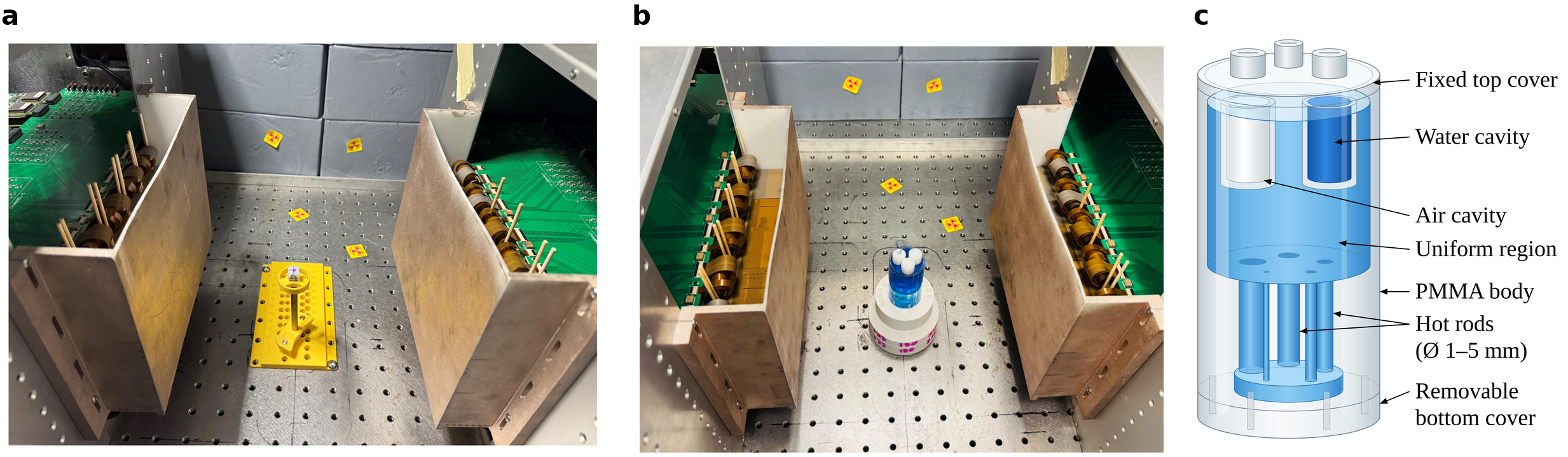}
\caption{Set-up of the imaging acquisitions. (a) The $^{22}$Na point source in its 1~cm acrylic cube on the translation stage between the two panels. (b) The \acrshort{nema} NU 4-2008 image-quality phantom standing vertically between the panels on its rotation stage. (c) Schematic of the phantom: hot-rod region (rods of 1--5~mm diameter) and uniform chamber with the air- and water-filled cold cylinders.}\label{nema-phantom-placement}
\label{fig:setup}
\end{figure}

\paragraph{Point-source acquisition.}
The $^{22}$Na point source was placed at the center of the \gls{fov} and translated along the horizontal in-panel direction ($x$) to offsets of 5, 10, 15, 25, 50, and 75~mm and along the vertical direction ($z$) to offsets of 5, 10, 15, 20, 25, and 40~mm. The coordinate convention used throughout this section is defined in Section~\ref{sec:spatial_res_eval}. The acquisition geometry is shown in Figure~\ref{fig:setup}a. Each acquisition included more than $10^{5}$ prompt coincidence counts.

\paragraph{Image-quality phantom acquisition.}
The phantom was imaged in six studies. The phantom was cleaned before each scan to remove residual activity. 20.7~mL of the fillable regions (the five rods and the large chamber, excluding the two cold cylinders) was filled with an $^{18}$F-FDG solution with an initial activity of 6.5--11.6~MBq at the start of the first acquisition. To mitigate limited-angle artifacts arising from the two-panel geometry, the phantom was placed vertically between the two \gls{czt} panels (Figure~\ref{fig:setup}b) on a custom-built rotation stage and acquired at eight orientations spaced $45^\circ$ apart over $360^\circ$ in the anti-clockwise direction. Each study comprised 16 acquisitions of 20~min, two passes over the eight orientations, for 96 acquisitions in total. All 96 acquisitions were used for the frame-loss and randoms analysis (Section~\ref{sec:sensitivity}) and for the image reconstruction. The full activity range was used, rather than only the acquisitions at or below the 3.7~MBq prescribed by \gls{nema} NU 4-2008, to provide enough coincidences for image reconstruction.

\subsection{Image Reconstruction}\label{sec:reconstruction}

All experimental data were collected in list-mode format. Coincidence detection followed the pipeline described in Section~\ref{sec:daq_pipeline}, producing a list of three-dimensional coincidence interaction coordinates with associated cathode--cathode timestamps.

For the image-quality phantom, the NEMA phantom was mounted on a custom-built rotation holder and physically rotated in $45^\circ$ increments over a full $360^\circ$ rotation. The list-mode coincidence coordinates acquired at each orientation were subsequently rotated digitally in the anticlockwise direction by the corresponding angular offset to align them with the reference orientation ($0^\circ$). The resulting list-mode data were concatenated into a single dataset, corrected using the normalization data, and subsequently reconstructed into a three-dimensional image using the \gls{mlem} algorithm. The reconstructed image grid had a voxel size of $0.5 \times 0.5 \times 0.5\ \text{mm}^3$ and dimensions of $400 \times 400 \times 160$ voxels, covering a reconstructed \gls{fov} of $200 \times 200 \times 80$~mm$^3$. The system model implemented in the forward projector consisted of geometric line-of-response projection only; no detector-response, attenuation, or scatter modeling was applied. The initial estimate was a uniform image, and the algorithm was run for 100 iterations. The influence of MLEM iteration count on noise amplification was investigated by quantifying the percentage standard deviation within the uniform region across different reconstruction iterations. Based on the observed trade-off between noise amplification, recovery coefficients, and spillover ratios, the reconstructed image at the 40th iteration was selected for quantitative image-quality analysis.

For the point-source acquisitions, the list-mode coincidences were rebinned using \gls{ssrb} and reconstructed with the same \gls{mlem} parameters used for the image-quality phantom.

\subsection{Image-Based Performance Analysis}\label{sec:analysis}

\subsubsection{Spatial Resolution}\label{sec:spatial_res_eval}

A right-handed Cartesian coordinate system is used throughout this section. The $z$-axis is vertical (parallel to the phantom rotation axis); the $y$-axis is the orthogonal-panel direction (perpendicular to the two panel faces and parallel to the line connecting the two panel centers); and the $x$-axis is the in-panel horizontal direction (parallel to the panel faces, perpendicular to both $y$ and $z$). The two-dimensional image planes referenced in this work are accordingly the $xy$ (constant-$z$), $xz$ (constant-$y$), and $yz$ (constant-$x$) planes.

For each point-source position, a one-dimensional intensity profile was extracted from the reconstructed image along each of the three principal axes ($x$, $y$, $z$). Each profile was fit with a one-dimensional Gaussian on a linear background, and the spatial resolution along that axis is reported as the FWHM of the fitted Gaussian. The resolution anisotropy associated with the limited-angle two-panel geometry is summarized by the ratio $\mathrm{FWHM}_y / \mathrm{FWHM}_x$ at each evaluated position; the $y$-direction is the geometrically expected long axis of the limited-angle point spread function.

\subsubsection{Image-Quality Metrics}\label{sec:image_quality}

Image-quality metrics were computed from the reconstructed image-quality-phantom image. The metric definitions follow \gls{nema} NU 4-2008, with the reconstruction departures noted in Section~\ref{sec:reconstruction}.

The recovery coefficient (\gls{rc}) was computed for each of the five hot rods (1, 2, 3, 4, and 5~mm diameter) as
\begin{equation}
    \mathrm{RC} = \frac{\mu_{\text{rod}}}{\mu_{\text{uniform}}},
\end{equation}
where $\mu_{\text{rod}}$ is the mean voxel value along the rod's central line profile across its 10~mm length, and $\mu_{\text{uniform}}$ is the mean voxel value over the central uniform-region cylindrical ROI ($22.5$~mm diameter, $10$~mm long, following \gls{nema} NU 4-2008).

The spillover ratios (\gls{sor}) into the air- and water-filled cold cylinders were computed as
\begin{equation}
    \mathrm{SOR}_{\text{water}} = \frac{\mu_{\text{water}}}{\mu_{\text{uniform}}},
    \qquad
    \mathrm{SOR}_{\text{air}}   = \frac{\mu_{\text{air}}}{\mu_{\text{uniform}}},
\end{equation}
where $\mu_{\text{water}}$ and $\mu_{\text{air}}$ are the mean voxel values over cylindrical ROIs ($4$~mm diameter, $7.5$~mm long) centered on the corresponding cold cylinders.

Image noise in the uniform region was quantified by the percentage standard deviation (\%STD), computed as
\begin{equation}
    \%\mathrm{STD} = \frac{\sigma_{\text{uniform}}}{\mu_{\text{uniform}}} \times 100\%,
\end{equation}
where $\sigma_{\text{uniform}}$ is the standard deviation of voxel values in the central uniform-region ROI.

The \gls{cnr} for each hot rod was computed as a single combined measure of recovery and noise:
\begin{equation}
    \mathrm{CNR} = \frac{\mu_{\text{rod}} - \mu_{\text{uniform}}}{\sigma_{\text{uniform}}}.
\end{equation}
\section{Results}\label{sec:results}

This section reports the as-built performance characterization of the two-panel system and the imaging-based metrics derived from the spatial-resolution and image-quality phantom acquisitions described in Section~\ref{sec:methods}.

\subsection{Performance Characterization}\label{sec:results-perf-char}

\subsubsection{Energy Resolution}\label{sec:results-energy}

\begin{figure}[htbp]
    \centering
    \includegraphics[width=\textwidth]{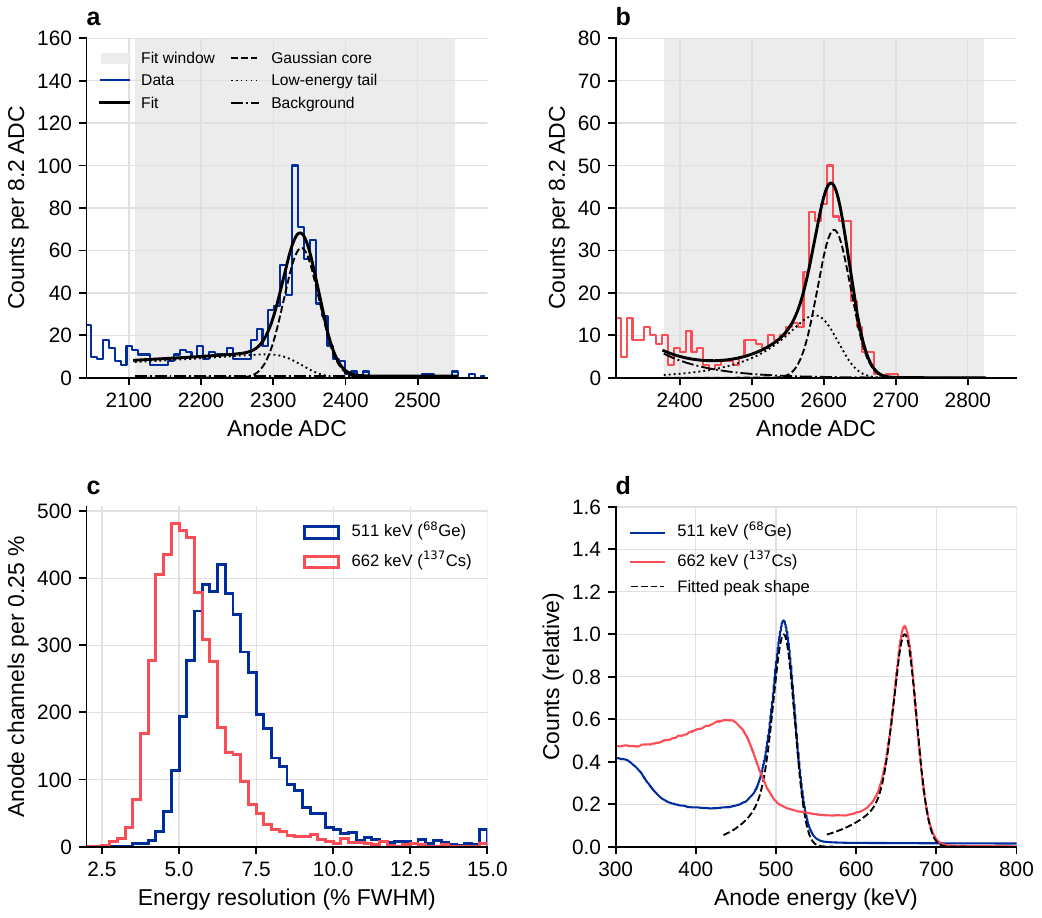}
    \caption{Anode energy resolution of the 4,682 (75.0\%) calibrated anode channels without depth correction (energy-calibration acquisitions). (\textbf{a}, \textbf{b}) Spectra of the channel closest to the median resolution and counts at 511~keV (\textbf{a}) and 662~keV (\textbf{b}), in \gls{adc} units: fit window (gray), fit of Eq.~(\ref{eq:anode-fit}) (solid) with its Gaussian core (dashed), low-energy tail (dotted) and background (dash-dot). (\textbf{c}) Per-channel resolution at 511~keV (blue) and 662~keV (red), 0.25\% bins. The 28 channels above 15\% are in the last bin. (\textbf{d}) Summed system anode spectra in keV, scaled to the maximum of the fitted photopeak (dashed).}
    \label{fig:system-energy-resolution-511}
\end{figure}

The system-wide energy resolution at 511~keV and 662~keV was characterized using the per-channel ADC$\rightarrow$keV calibration described in Section~\ref{sec:detector_char}. Table~\ref{energy-resolution-summary} and Fig.~\ref{fig:system-energy-resolution-511} summarize their energy resolution, measured on anode hits without depth correction. Fig.~\ref{fig:system-energy-resolution-511}a,b show the fits for the channel closest to the median resolution and counts. Fig.~\ref{fig:system-energy-resolution-511}c,d show the distribution of the anode channel energy resolution for both 511~keV and 662~keV energy (Fig.~\ref{fig:system-energy-resolution-511}c) and the summed spectrum of the anodes from both acquisitions with the photopeak fit of Eq.~(\ref{eq:anode-fit}) applied (Fig.~\ref{fig:system-energy-resolution-511}d).

\begin{table}[htbp]
\caption{Per-channel anode energy resolution (FWHM, \% of the line energy) over the 4,682 (75.0\%) calibrated anode channels without depth correction, and \acrshort{fwhm} of their summed spectrum.}\label{energy-resolution-summary}
\centering
\begin{tabular}{@{}lllll@{}}
\toprule
Photopeak & Median (IQR) & Mean $\pm$ \acrshort{std} & Summed spectrum & $n$ \\
\midrule
511~keV ($^{68}$Ge)  & 6.58 (5.84--7.52) & $6.91 \pm 1.77$ & 6.65 & 4,682 \\
662~keV ($^{137}$Cs) & 5.24 (4.61--6.00) & $5.48 \pm 1.43$ & 5.53 & 4,682 \\
\bottomrule
\end{tabular}
\end{table}

\subsubsection{Depth of Interaction}\label{sec:results-doi}

\begin{figure}[htbp]
    \centering
    \includegraphics[width=\textwidth]{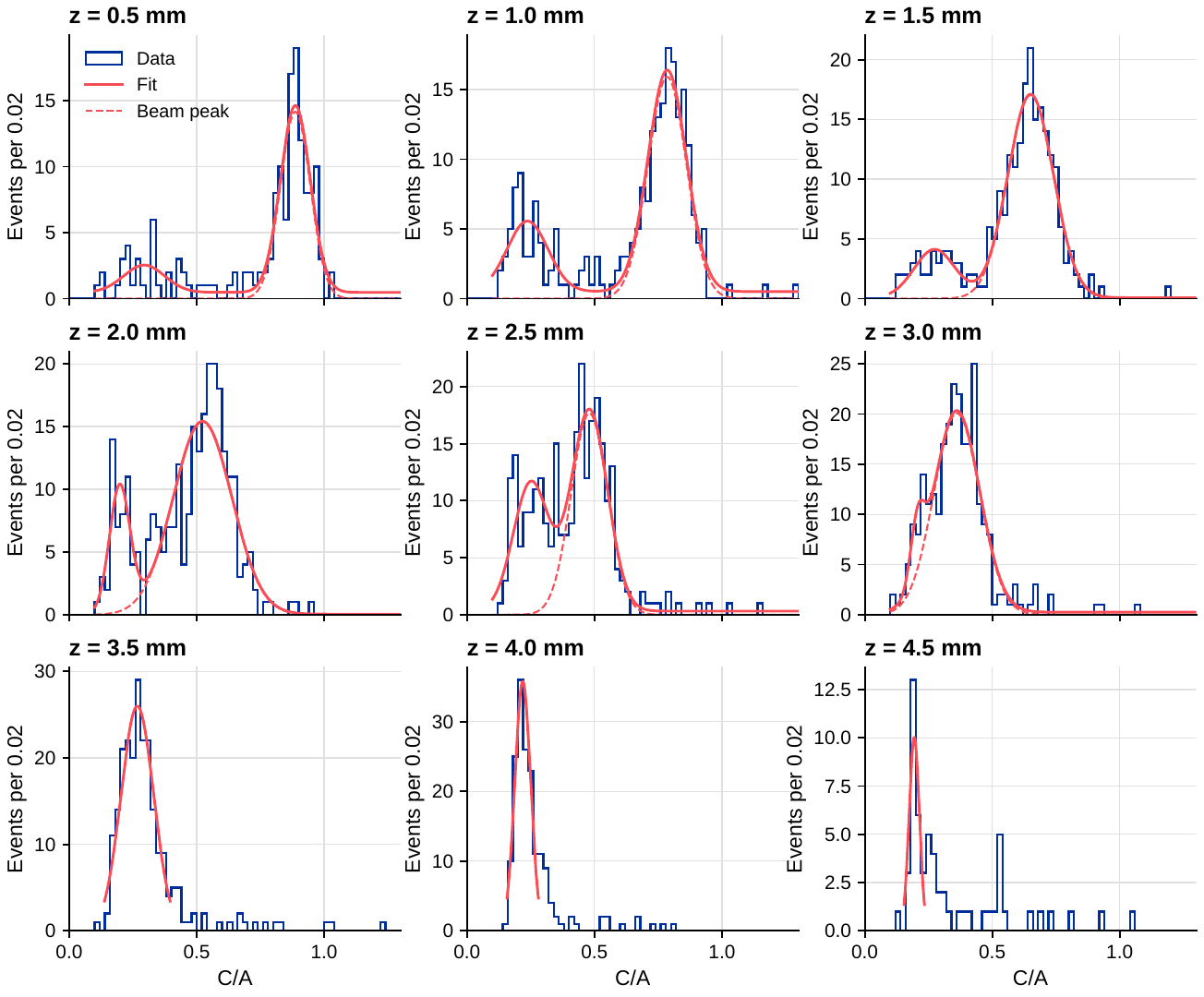}
    \caption{C/A distributions of the front cathode strip at beam positions $z = 0.5$--$4.5$~mm from the cathode plane (one crystal, anode energy $662~\text{keV} \pm 8\%$, cathode bias $-600$~V and steering bias $-80$~V; bins of 0.02). Solid: fit of the beam-peak Gaussian, a Gaussian for the low-C/A population and a constant background. Dashed: the beam-peak Gaussian fit.}
    \label{fig:doi-ca-overlay}
\end{figure}

\begin{figure}[htbp]
    \centering
    \includegraphics[width=0.7\textwidth]{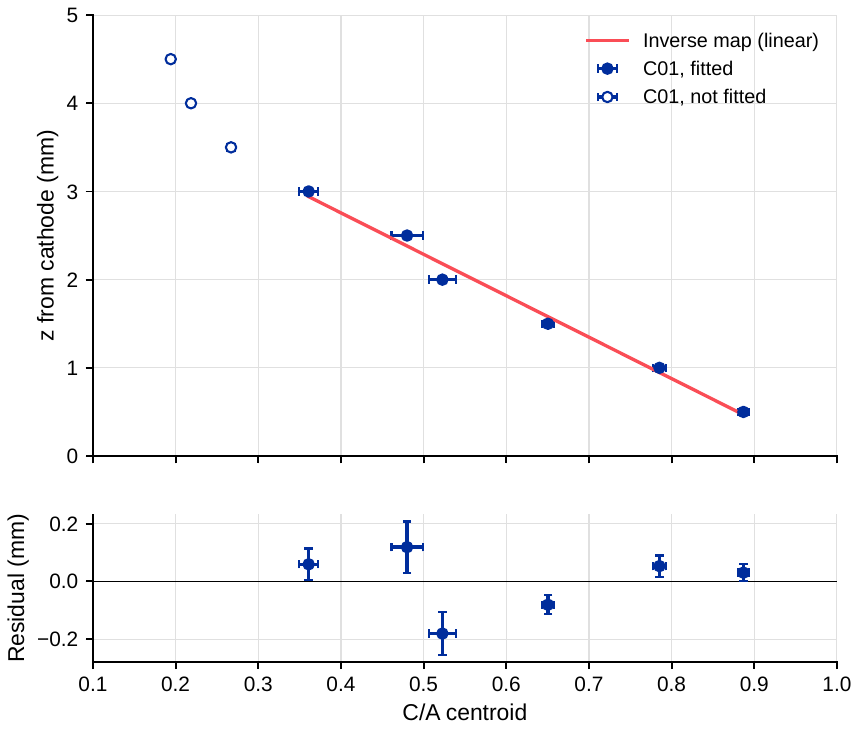}
    \caption{Top: beam position $z$ (from the cathode plane) versus the fitted C/A centroid of the front cathode strip (C01). Filled markers: positions used for the map. Open markers: positions at the cathode-threshold floor, not used. Line: linear map of Eq.~(\ref{eqn:doi-map}), $z(r) = 4.64 - 4.70\,r$~mm. Bottom: fit residuals.}
    \label{fig:doi-inverse-map}
\end{figure}

The count rate of the illuminated crystal rose from the background level at $z = 0$ to a plateau between $z = 1.0$ and 3.0~mm and fell over the last three positions (3.5--4.5~mm), where the cathode signal approaches the cathode trigger threshold. Fig.~\ref{fig:doi-ca-overlay} shows the C/A distributions of the front cathode strip at the nine positions $z = 0.5$--$4.5$~mm (58--276 recorded events per position). Between $z = 0.5$ and 3.0~mm the beam peak is well separated from the low-C/A population, and its fitted centroid falls from $\bar r = 0.887$ at $z = 0.5$~mm to 0.361 at 3.0~mm, a slope of $-0.21~\text{mm}^{-1}$, with Gaussian widths $\sigma_r = 0.06$--$0.12$ (Table~\ref{tab:doi-z}). Beyond 3.0~mm the centroid levels off at 0.19--0.27 because the cathode amplitude falls below the trigger threshold of about 100~keV, so the C/A response does not resolve the last 1.5--2~mm before the anode plane in this measurement. The inverse map fitted to the six resolved positions (Eq.~(\ref{eqn:doi-map}), Fig.~\ref{fig:doi-inverse-map}) gives $z_0 = 4.64$~mm and $a = 4.70$~mm, i.e.\ $z(r) = 4.64 - 4.70\,r$~mm, for $0.36 \le r \le 0.89$. Converting the widths through the slope of this map gives $\mathrm{FWHM}_z$ between 0.65~mm (at $z = 0.5$~mm) and 1.27~mm (at 2.0~mm), and 0.92~mm on average (Table~\ref{tab:doi-z}).

\begin{table}[htbp]
\caption{Beam peak of the C/A distribution of the front cathode strip at each beam position $z$ from the cathode plane. Columns for selected events, fitted centroid $\bar r$ and width $\sigma_r$, and depth resolution $\mathrm{FWHM}_z = 2.355\,\sigma_r\,\lvert \mathrm{d}z/\mathrm{d}r \rvert$ with $\lvert \mathrm{d}z/\mathrm{d}r \rvert = 4.70 \pm 0.28$~mm from Eq.~(\ref{eqn:doi-map}). At 3.5--4.5~mm the beam peak is not resolved, because the cathode signal of events far from the cathode falls below threshold and because of overlap with the low-C/A peak.}\label{tab:doi-z}
\centering
\begin{tabular}{@{}rrccc@{}}
\toprule
$z$ (mm) & Events & $\bar r$ & $\sigma_r$ & $\mathrm{FWHM}_z$ (mm) \\
\midrule
0.5 & 153 & $0.887 \pm 0.006$ & $0.059 \pm 0.006$ & $0.65 \pm 0.08$ \\
1.0 & 229 & $0.785 \pm 0.008$ & $0.075 \pm 0.006$ & $0.84 \pm 0.08$ \\
1.5 & 235 & $0.650 \pm 0.007$ & $0.089 \pm 0.006$ & $0.99 \pm 0.09$ \\
2.0 & 276 & $0.523 \pm 0.016$ & $0.115 \pm 0.015$ & $1.27 \pm 0.18$ \\
2.5 & 273 & $0.480 \pm 0.019$ & $0.071 \pm 0.019$ & $0.79 \pm 0.21$ \\
3.0 & 261 & $0.361 \pm 0.012$ & $0.090 \pm 0.015$ & $0.99 \pm 0.18$ \\
3.5 & 229 & $0.267 \pm 0.005$ & -- & not resolved \\
4.0 & 173 & $0.219 \pm 0.003$ & -- & not resolved \\
4.5 & 58 & $0.194 \pm 0.003$ & -- & not resolved \\
\bottomrule
\end{tabular}
\end{table}

\subsubsection{Coincidence Time Resolution}\label{sec:results-ctr}

\begin{figure}[htbp]
    \centering
    \includegraphics[width=\linewidth]{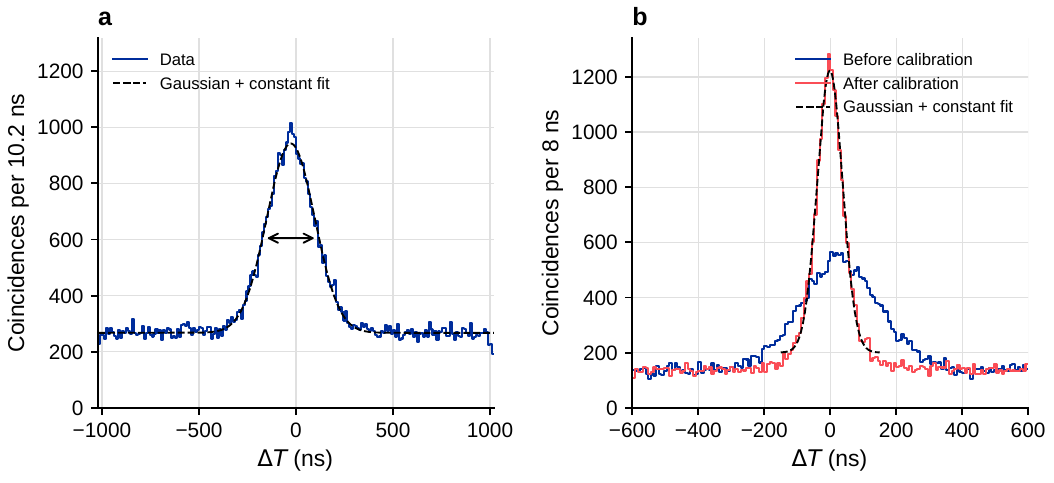}
    \caption{Cathode--cathode coincidence time difference $\Delta T$ (panel~2 minus panel~1), $^{22}$Na timing acquisition. (\textbf{a}) Without time calibration (anode--cathode window 25 \gls{cts}; 10.2~ns bins over the full $\pm 1020$~ns range). Dashed: Gaussian-plus-constant fit, with its \acrshort{fwhm} (arrow). (\textbf{b}) Anode--cathode window 50 \gls{cts}, before (blue) and after (red) the per-cathode time calibration, 8~ns bins over a $\pm 600$~ns range. Dashed: Gaussian-plus-constant fit to the calibrated distribution over $\pm 150$~ns.}
    \label{fig:coincidence_time_resolution}
\end{figure}

Fig.~\ref{fig:coincidence_time_resolution}a shows the cathode--cathode time difference $\Delta T$ of 74,167 prompt coincidences from the $^{22}$Na point source, computed as described in Section~\ref{sec:timing} without per-channel time calibration. The distribution is a Gaussian peak on a flat background that extends across the whole $\pm 1000$~ns coincidence window; the Gaussian component contains 28\% of the prompt coincidences. The fitted \gls{ctr} is $291 \pm 3$~ns \acrshort{fwhm}.

After the per-cathode time calibration of Section~\ref{sec:timing}, the \gls{ctr} of the normalization data was 91.1~ns, and 92.9~ns when each half of the data was calibrated with coefficients fitted on the other half, so the model does not over-fit. Applying the cathode calibration coefficients to the $^{22}$Na timing acquisition, which was not used in the fit, the calibration gave a \gls{ctr} of $90.4 \pm 1.5$~ns \acrshort{fwhm}.

\subsubsection{Randoms and Frame Loss}\label{sec:results-sensitivity}

The calibration acquisitions lost no data frames. The $^{22}$Na point-source acquisitions lost 73--87\% of their data frames. In the image-quality phantom acquisitions the frame loss was 38--67\% in the first acquisition of each study and fell as the activity decayed. The frame loss was 17--42\% over each study and 31\% over all 96 phantom acquisitions. One phantom acquisition, during which eight of the ten nodes sent about 30 times their usual data rate, lost 86\%. The normalization acquisitions lost 0--58\% of their data frames, 19\% overall.

\begin{figure}[htbp]
    \centering
    \includegraphics[width=\textwidth]{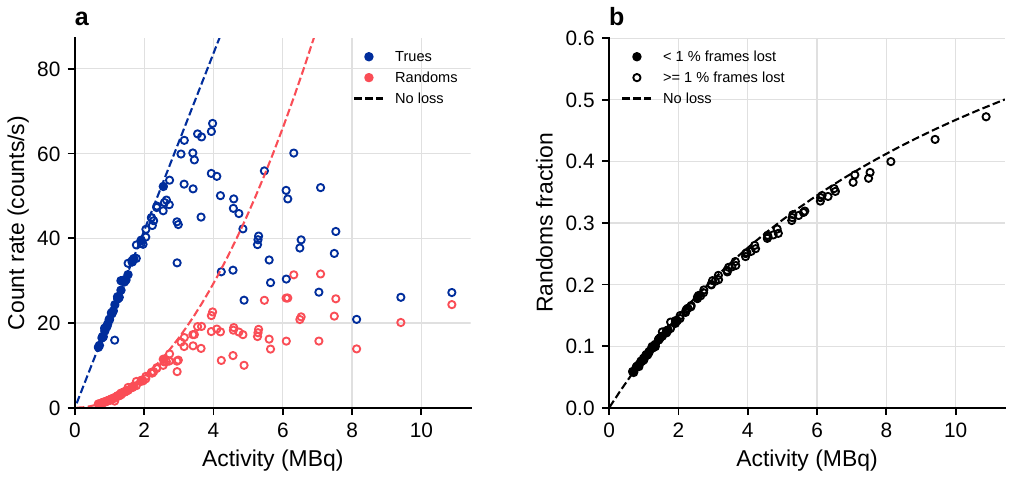}
    \caption{Count rates of the 96 image-quality phantom acquisitions in the coincidence window of the images ($\pm 10$ \gls{cts}, anode--cathode window 25 \gls{cts}) against the activity at the midpoint of each 20-min acquisition. (\textbf{a}) Trues (prompts minus randoms; blue) and randoms (red) per second; (\textbf{b}) randoms fraction. Filled markers: frame loss below 1\%. Open markers: 1\% or more frame loss. Dashed: rates expected without frame loss. The open point far below the trues line at 1.1~MBq is the acquisition with the excess data rate (86\% frame loss). All 96 acquisitions were used to reconstruct the image.}
    \label{fig:countrate}
\end{figure}

Fig.~\ref{fig:countrate} shows the trues and randoms rates of the image-quality phantom acquisitions in the coincidence window of the images. Random coincidences made up 5.7--47\% of the prompt coincidences of a phantom acquisition, rising with activity. Over each study randoms were 19.8--25.8\% of the prompt coincidences, and over all 96 acquisitions used for the image 22.3\% (1,275,926 of 5,720,941 prompt coincidences).

\subsection{Spatial Resolution}\label{sec:results-spatial-res}

\begin{figure}[htbp]
\centering
\includegraphics[width=1\textwidth]{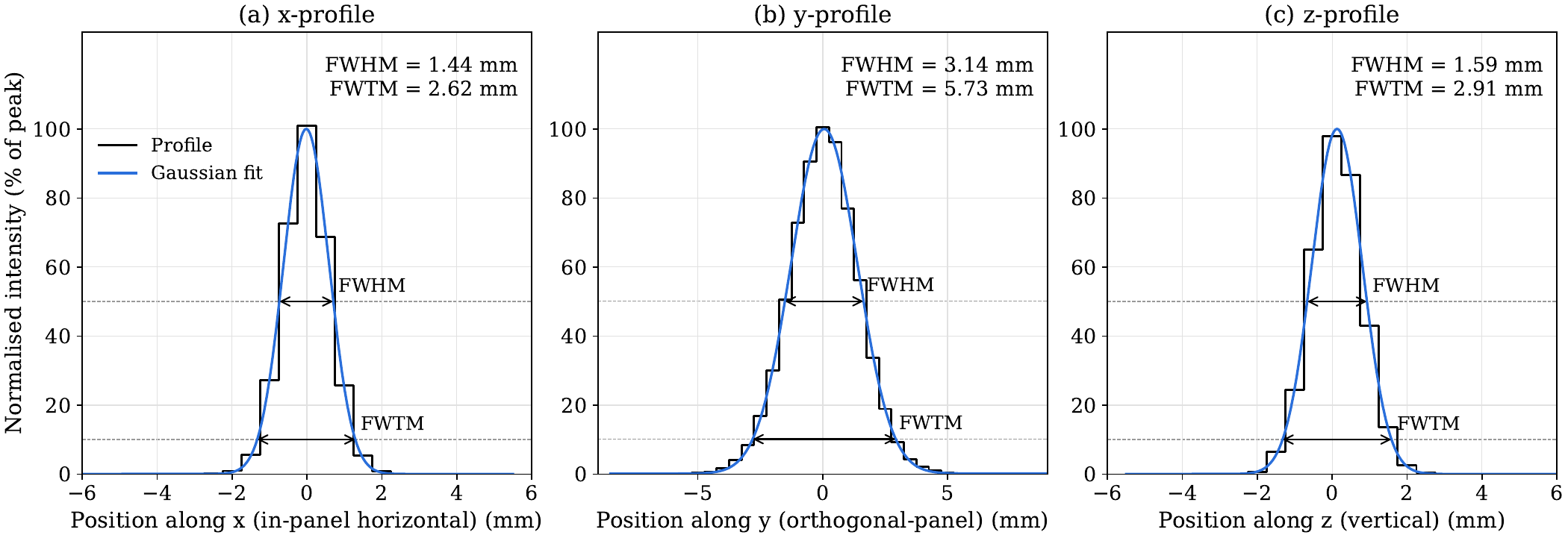}
\caption{A typical response function with \gls{fwhm} and \gls{fwtm}.}\label{response-function-illustration}
\end{figure}

\begin{figure}[htbp]
\centering
\includegraphics[width=0.9\textwidth]{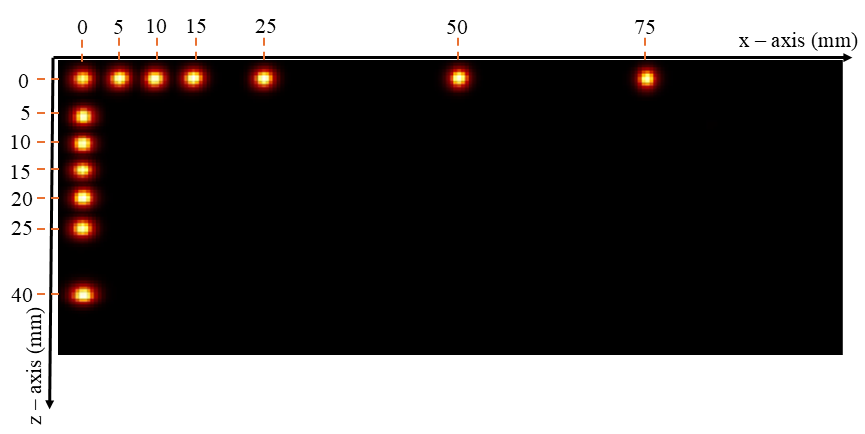}
\caption{\gls{mlem} reconstruction of the $^{22}$Na point source at the evaluated positions.}\label{point-source-reconstruction}
\end{figure}

Spatial resolution was quantified along each of the three principal axes of the reconstructed-image coordinate system defined in Section~\ref{sec:spatial_res_eval} ($x$ in-panel horizontal, $y$ orthogonal-panel, $z$ vertical). For each evaluated point-source position, a one-dimensional Gaussian was fit to the corresponding profile through the reconstructed point-spread function, and the FWHM is reported in Table~\ref{spatial-resolution-table}. The resolution anisotropy ratio $\mathrm{FWHM}_y / \mathrm{FWHM}_x$ summarizes the limited-angle elongation expected for the two-panel geometry along the orthogonal-panel direction. A typical fitted response function with \gls{fwhm} and \gls{fwtm} is illustrated in Figure~\ref{response-function-illustration}, and the reconstructed point source at each evaluated position is shown in Figure~\ref{point-source-reconstruction}.

\begin{table}[htbp]
\caption{Spatial resolution at the evaluated point-source positions. FWHM is reported in mm along each principal axis; the anisotropy ratio quantifies the limited-angle elongation along the orthogonal-panel direction.}\label{spatial-resolution-table}
\centering
\begin{tabular}{llllll}
\toprule
$x$ offset & $z$ offset & FWHM$_x$ & FWHM$_y$ & FWHM$_z$ & FWHM$_y$/FWHM$_x$ \\
(mm) & (mm) & (mm) & (mm) & (mm) & \\
\midrule
0  & 0  & 1.44 & 3.14 & 1.59 & 2.19 \\
5  & 0  & 1.46 & 3.08 & 1.61 & 2.11 \\
10 & 0  & 1.48 & 2.90 & 1.56 & 1.96 \\
15 & 0  & 1.42 & 3.07 & 1.52 & 2.16 \\
25 & 0  & 1.42 & 3.60 & 1.52 & 2.54\\
50 & 0  &  1.26 & 4.18 & 1.58 & 3.31\\
75 & 0  & 1.31 & 5.88 & 1.55 & 4.50\\
0  & 5  & 1.38 & 2.86 & 1.55 & 2.07 \\
0  & 10 &  1.39 & 2.74 & 1.47 & 1.97\\
0  & 15 &  1.44 & 2.85 & 1.40 & 1.98\\
0  & 20 &  1.43 & 2.90 & 1.56 & 2.03\\
0  & 25 & 1.54 & 3.52 & 1.57 & 2.28\\
0  & 40 &  1.77 &3.64 & 1.46 & 2.06\\
\bottomrule
\end{tabular}
\end{table}

\subsection{Image Quality}\label{sec:results-image-quality}

\begin{figure}[htbp]
\centering
\includegraphics[width=1\textwidth]{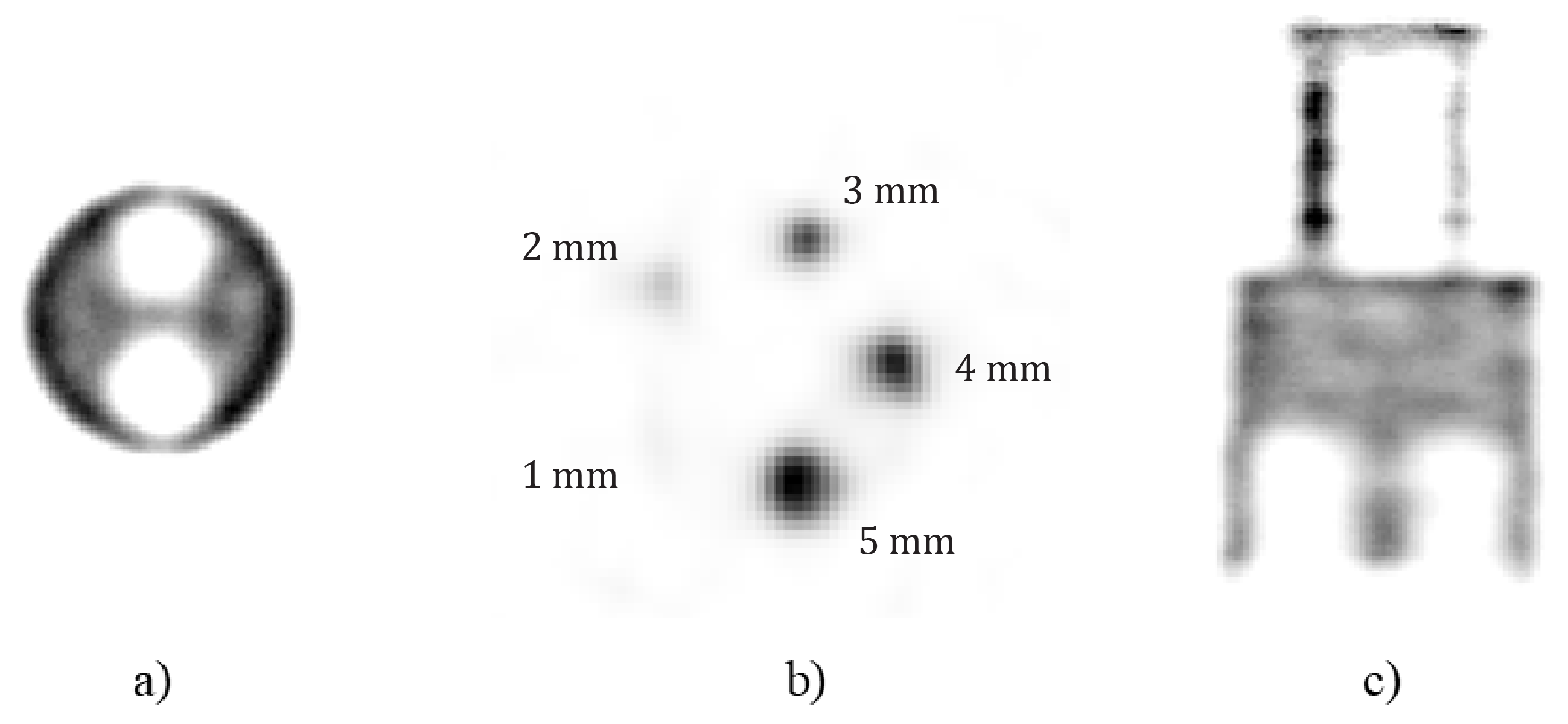}
\caption{Reconstruction of \gls{nema} NU 4-2008 phantom using \gls{mlem}. (\textbf{a}) The air- and water-filled cold-cylinder region; (\textbf{b}) concatenation of 1~cm hot-rod slices; (\textbf{c}) sagittal view of the reconstructed \gls{nema} phantom.}\label{nema-phantom-reconstruction}
\end{figure}

Image-quality metrics were derived from the reconstructed image of the image-quality phantom acquisitions described in Section~\ref{sec:imaging_experiments} using the metric definitions of Section~\ref{sec:image_quality}. The reconstructed phantom image is shown in Figure~\ref{nema-phantom-reconstruction}, with panel (a) showing the air- and water-filled cold-chamber region, panel (b) showing concatenated 1~cm transaxial slices through the hot-rod region (rod diameters 1--5~mm), and panel (c) showing a sagittal view through the active volume.

\subsubsection{Visual Hot-Rod Discriminability}

Visual inspection of the reconstructed image (Figure~\ref{nema-phantom-reconstruction}b) indicates that hot rods of diameter 2 mm and larger are clearly discriminable. The 1~mm rod is at or below the resolution limit of the present reconstruction configuration.

\subsubsection{Uniformity}

Uniformity was evaluated using the central uniform region of the \gls{nema} NU 4-2008 image-quality phantom. A cylindrical \gls{roi} (22.5~mm diameter, 10~mm long, following Section~\ref{sec:image_quality}) was placed over the uniform compartment. The mean voxel intensity within this \gls{roi} and its standard deviation were used to compute the percentage standard deviation (\%STD) of Section~\ref{sec:image_quality}. Results are reported in Table~\ref{uniformity-table}.

\begin{table}[htbp]
\caption{Uniformity in the central uniform region of the \gls{nema} NU 4-2008 image-quality phantom.}\label{uniformity-table}
\centering
\begin{tabular}{lllll}
\toprule
 & Mean & Maximum & Minimum & \%STD \\
\midrule
Uniformity & 1.000 & 1.375 & 0.689 & 8.52 \\
\bottomrule
\end{tabular}
\end{table}

\subsubsection{Recovery Coefficients and Contrast-to-Noise Ratio}

Recovery coefficients (\acrshort{rc}) and contrast-to-noise ratios (\gls{cnr}) were computed for each of the five hot-rod regions (1, 2, 3, 4, and 5~mm diameter) following the definitions of Section~\ref{sec:image_quality}. For each rod, the mean voxel value along the central line profile was divided by the mean voxel value over the central uniform-region \gls{roi} to obtain the \gls{rc}, and the \gls{cnr} was computed as $(\mu_\mathrm{rod} - \mu_\mathrm{uniform})/\sigma_\mathrm{uniform}$. Both metrics, together with the per-rod uncertainty on the recovery coefficient, are summarized in Table~\ref{hot-rod-metrics-table}.

\begin{table}[htbp]
\caption{Recovery coefficient and contrast-to-noise ratio for each hot-rod region of the \gls{nema} NU 4-2008 image-quality phantom.}\label{hot-rod-metrics-table}
\centering
\begin{tabular}{llll}
\toprule
Rod Diameter (mm) & RC & \%STD (RC) & CNR \\
\midrule
1 & 0.054 &  30.64 & 0.35\\
2 & 0.299 & 25.87 & 1.95 \\
3 & 0.458 & 22.72 & 2.98 \\
4 & 0.750 & 17.17 & 4.89 \\
5 & 0.846 & 21.15 & 5.51 \\
\bottomrule
\end{tabular}
\end{table}

\subsubsection{Spillover Ratios}

Spillover ratios (\acrshort{sor}) were computed for the air- and water-filled cold cylinders following Section~\ref{sec:image_quality}. The mean voxel value over each cold-cylinder \gls{roi} was divided by the mean voxel value over the central uniform-region \gls{roi}. Results are reported in Table~\ref{spillover-ratios-table}. As detailed in Section~\ref{sec:reconstruction}, the reconstruction pipeline applies normalization only; no attenuation or scatter correction is applied, and the reported \gls{sor} values therefore reflect the combined contribution of system blurring, residual scatter, positron range, and the rebinning step used to combine the eight rotational orientations.

\begin{table}[htbp]
\caption{Spillover ratios into the air- and water-filled cold cylinders of the \gls{nema} NU 4-2008 image-quality phantom.}\label{spillover-ratios-table}
\centering
\begin{tabular}{lll}
\toprule
Region & SOR (\%) & \%STD \\
\midrule
Water-filled cylinder & 12.79 & 29.37 \\
Air-filled cylinder   &  24.03 & 22.47\\
\bottomrule
\end{tabular}
\end{table}
\section{Discussion}\label{sec:discussion}

This study presents the first full imaging of a scaled-up dual-panel cross-strip \gls{czt} \gls{pet} system, showing clear visualization of hot rods and derived quantifiable metrics for \gls{rc}, \gls{sor}, and uniformity in the imaging phantom. These results were achieved despite a limited-angle geometry, which was overcome using a combination of system rotation and \gls{mlem} reconstruction algorithms. It is plausible for a system with only two \gls{czt} detector panels to clearly visualize four out of five hot rod groups in a resolution phantom. This level of performance is attributable to the high intrinsic spatial resolution of \gls{czt} and the use of iterative reconstruction algorithms which effectively compensate for the limited number of projection angles.

The count rate of the acquisitions reported here was limited by the acquisition computer, not by the detectors. All nodes share one list-mode writer, which for these acquisitions wrote to an external USB disk and sustained at most about $3$--$4.5 \times 10^{4}$ data frames per second. Data arriving at higher rates were discarded by the writer, and as a consequence point-source acquisitions lost 73--87\% of their data and the phantom acquisitions up to 86\%, unevenly across the readout nodes. Writing to a faster internal solid-state drive will raise the count rate at which acquisitions can be run.

Regarding image reconstruction, the \gls{mlem} algorithm relies heavily on hyper-parameters; because manual tuning is inherently time-consuming, developing an automated hyper-parameter tuning framework would significantly streamline the workflow. Furthermore, since \gls{mlem} is an iterative approach, implementing a machine learning-based image reconstruction approach optimized for list-mode data could deeply impact core image quality metrics, particularly in mitigating noise and enhancing contrast.

Future work should pursue complementary directions: system-level scaling and stability studies, reconstruction innovation, and application-specific validation. On the hardware front, improving calibration robustness will directly translate to higher sensitivity. Finally, targeted application studies in head-and-neck or brain-adjacent fields with different phantoms---and, ultimately, pilot human contexts---are warranted to confirm that the panel-based \gls{czt} architecture provides clinically meaningful gains in small-lesion detectability, and quantification.
\section{Conclusion}\label{sec:conc}

We assembled and characterized a dual-panel \gls{pet} scanner of 160 edge-on cross-strip \gls{czt} crystals. Over 4,682 calibrated anode channels the energy resolution was $6.9 \pm 1.8$\% \gls{fwhm} at 511~keV (mean $\pm$ \acrshort{std} over anodes; median \EresMedFiveEleven). The \gls{ctr} was \CTRfwhm{} \gls{fwhm} before time calibration and \CTRcal{} \gls{fwhm} after a per-cathode time calibration. At the center of the \gls{fov} the reconstructed spatial resolution was 1.44, 3.14 and 1.59~mm \gls{fwhm} along the in-panel horizontal, orthogonal-panel and vertical directions; the elongation along the orthogonal-panel direction is a result of limited-angle artifacts expected of a dual-panel system.

Image-quality phantom measurements demonstrated clear visualization of hot rods with diameters of 2~mm and larger and promising recovery coefficients for the 4 and 5~mm structures. The reconstruction iteration analysis revealed a trade-off between image uniformity, activity recovery, and spillover, emphasizing the importance of reconstruction parameter optimization.

The count rate of the acquisitions reported here was limited by the acquisition computer, which lost up to 87\% of the data. This limit has since been identified and addressed. The next steps are measurements of absolute sensitivity and count-rate performance without data loss.
\section*{Declarations}\label{sec:declarations}

\subsection*{Ethics approval and consent to participate}
Not applicable. This study does not involve human participants, human data, or animals.

\subsection*{Consent for publication}
Not applicable. This manuscript does not contain any individual person's data in any form (including individual details, images, or videos).

\subsection*{Availability of data and material}
The datasets generated during the current study are available from the corresponding author upon reasonable request. The image reconstruction and quantitative image analysis code developed in this study will be made available through the Radiological Instrumentation Laboratory (RIL) GitHub repository upon publication of this manuscript.

\subsection*{Competing interests}
The authors declare that they have no competing interests.

\subsection*{Funding}
This work was supported by the National Institute of Biomedical Imaging and Bioengineering (NIBIB) of the National Institutes of Health under Award Numbers R01EB028091 and UH3EB034686.

\subsection*{Authors' contributions}
{GR led the initial manuscript draft and structure. GS, GR, PGB, and MT all contributed to the initial draft, revisions and editing of the manuscript. GS and PGB authored final revisions. GR and PGB developed the PET processing pipeline. MT designed and manufactured collimator for the depth-of-interaction experiment. GR advised and designed imaging experiments and adapted measurement protocols following NEMA NU 4. GS prepared FDG and filled phantoms for acquisitions. PGB carried out acquisitions and processing of acquisitions. GR led the development of image reconstruction software and advised image analysis. PGB worked on imaging analysis. GS worked on calibration software and analysis code. RH provided support on acquisition and readout firmware. SA conceptualized the study, supervised the work, and provided revisions. All authors read and approved the final manuscript.}

\subsection*{Acknowledgements}
The authors thank Muhammad Nasir Ullah (Stanford University) for technical assistance with the normalization and performance evaluation.

\backmatter
\printnoidxglossary[type=\acronymtype, title={List of Abbreviations}, sort=word]
\bibliography{sn-bibliography}

\end{document}